\documentclass[11pt,a4paper]{article}
\usepackage[margin=24mm,top=22mm,bottom=22mm,headheight=15pt,headsep=13pt]{geometry}
\usepackage[T1]{fontenc}
\usepackage{newtxtext}
\usepackage{amsmath,amsthm,mathtools}
\usepackage{newtxmath}
\usepackage{microtype,graphicx,xcolor,tikz}
\usepackage[font=small,labelfont=bf,labelsep=period]{caption}
\usepackage{hyperref}
\usepackage{bookmark}
\definecolor{ink}{HTML}{143B57}
\definecolor{sea}{HTML}{08746E}
\definecolor{slate}{HTML}{526270}
\hypersetup{colorlinks=true,linkcolor=ink,citecolor=sea,urlcolor=sea,
 pdftitle={Exponential lower bounds on approximate stabilizer rank from planar tensor stability},
 pdfauthor={Farrokh Labib, Vincent Russo},
 pdfsubject={Exponential lower bounds for T and CCZ states}}
\title{Exponential lower bounds on approximate stabilizer rank\\[2pt]
from planar tensor stability}
\author{Farrokh Labib\\[2pt]
  \normalsize Unitary Foundation, San Francisco, CA, USA\\
  \small\href{mailto:farrokh@unitary.foundation}{\texttt{farrokh@unitary.foundation}}
  \and Vincent Russo\\[2pt]
  \normalsize IonQ Inc.\\
  \small\href{mailto:vincent.russo@ionq.co}{\texttt{vincent.russo@ionq.co}}}
\date{14 December 2026}
\newtheorem{theorem}{Theorem}
\newtheorem{lemma}[theorem]{Lemma}
\newtheorem{corollary}[theorem]{Corollary}
\newcommand{\ket}[1]{\lvert #1\rangle}
\newcommand{\bra}[1]{\langle #1\rvert}
\newcommand{\F}{\mathbb F_2}
\newcommand{\C}{\mathbb C}
\newcommand{\op}{\mathrm{op}}
\newcommand{\CCZ}{\mathrm{CCZ}}
\newcommand{\cS}{\mathcal S}

\newcommand{\norm}[1]{\lVert #1\rVert}
\newcommand{\fnorm}[1]{\norm{#1}_{\mathrm F}}
\newcommand{\wt}{\operatorname{wt}}
\newcommand{\transpose}{{\scriptscriptstyle\mathsf{T}}}

\newcommand{\arxiv}[1]{\href{https://arxiv.org/abs/#1}{arXiv:#1}}
\begin{document}
\maketitle
\kern-20pt
\begin{abstract}
\noindent The approximate stabilizer rank $\chi_\delta(\psi)$ is the minimum
number of stabilizer states in a linear combination that approximates
$\psi$ to Euclidean error at most $\delta$. Prior to the recent developments
in tensor geometry, the best known lower bounds at fixed error were
nearly quadratic. Let $\psi_m$ denote $m$
copies of the $T$ state or the CCZ state. Using a
planar comparison theorem for tensors, we prove that
$\chi_\delta(\psi_m)\ge(1-\delta^2)2^{cm}$ for every $m\ge1$ and
$0\le\delta<1$, with $c=0.003403$ for $T$ and $c=0.013612$ for CCZ.
\end{abstract}

\section{Introduction}

A classical simulation of a Clifford+$T$ circuit can replace its $m$ non-Clifford
gates by a supply of $m$ copies of the magic state
$\ket T=(\ket0+e^{i\pi/4}\ket1)/\sqrt2$. The cost of simulating the resulting
stabilizer operations depends on how economically one can express
$\ket T^{\otimes m}$ as a linear combination of stabilizer states
\cite{BSS,BG}. How much can one save by allowing a small error?

An $\Omega(\sqrt m)$ lower bound on the exact stabilizer rank of
$\ket T^{\otimes m}$ was proved in~\cite{BSS} and improved to
$\Omega(m)$ in~\cite{PSV}. A linear bound for analogous
magic states in every prime dimension follows from higher-order Fourier
analysis~\cite{Lab}. For qutrits, an $\Omega(m/\log m)$ lower bound
holds for the Hadamard-eigenstate and Norrell orbits~\cite{LR}.

The planar spectral functionals of~\cite{EG} yield an exact rank lower
bound of $2^{m/384}$~\cite{LZ}. Combining these functionals with results on
semidirect sums of tensors and rectangular matrix multiplication exponents
gives a bound exceeding $2^{m/16}$ for products of arbitrary pure
non-stabilizer qubits~\cite{LZ}.
An exact bound excludes membership in a small stabilizer span but gives
no quantitative estimate of the distance to that span.

We address this distance question using the modular approximation theorem
of~\cite{ATG}. It applies to products of shared indices, such as the
identity matrix on two registers. We reconstruct a matrix $W$ from
repeated linear images of a single approximation to a tensor power of
the CCZ state. Scaling $WW^\dagger$ and subtracting a signed sum of
exact partial swaps then gives an approximation to the identity.
We used the rank-preserving error reduction of~\cite{Liu} in the first
version of this work~\cite{Hex}. Here we control the error directly in
the columns of $W$.

\subsection{Main result}
We first fix the error and let the number of copies grow. At any given
length, we also bound the overlap achievable with a given number of stabilizers.

For a unit vector $\psi$ on $n$ qubits, write
\[
 \chi_\delta(\psi)=
 \min\left\{R:\ \left\|\psi-\sum_{i=1}^{R}\alpha_i s_i\right\|_2\le\delta,\
       \alpha_i\in\C,\ s_i\text{ an }n\text{-qubit stabilizer state}\right\}.
\]
A stabilizer state is a Clifford image of $\ket{0}^{\otimes n}$. The approximating
vector may have arbitrary norm. The exact stabilizer rank is $\chi_0(\psi)$.
Write $\chi(v)$ for the exact rank of an arbitrary vector $v$.
Logarithms are binary unless written $\ln$.

For $a,b,c\in\{0,1\}$, define the CCZ gate by
$\CCZ\ket{abc}=(-1)^{abc}\ket{abc}$. Put $\zeta=e^{i\pi/4}$ and
$\ket{+}=(\ket0+\ket1)/\sqrt2$. For positive integers $m$ and $k$, write
\[
 t_m=\left(\frac{\ket0+\zeta\ket1}{\sqrt2}\right)^{\otimes m},
 \qquad c_k=(\CCZ\ket{+++})^{\otimes k}.
\]

For $0<\delta<1$, sparsification gives
$\chi_\delta(t_m)\le 1+\sec^{2m}(\pi/8)/\delta^2$~\cite{BBCCGH}.
Could a simulator that approximates $t_m$ by a stabilizer decomposition
use subexponentially many terms at fixed error? This question remained
open after a nearly quadratic lower bound~\cite{MT} and a subsequent
$\Omega(m^2/\log m)$ bound~\cite{SL}.
Theorem~\ref{thm:fixed} rules out such decompositions. Its proof relies on
the modular approximation theorem of~\cite{ATG}.

\begin{theorem}\label{thm:fixed}
Let $(\psi_m,c)$ be either $(t_m,0.003403)$ or $(c_m,0.013612)$.
For every fixed $0\le\delta<1$ and all sufficiently large $m$,
\[
 \chi_\delta(\psi_m)\ge 2^{cm}.
\]
For every $m\ge1$ and every nonzero vector $v$ on the
same registers as $\psi_m$,
\[
 \chi(v)\ge 2^{cm}
 \frac{|\langle\psi_m,v\rangle|^2}{\norm v_2^2}.
\]
In particular, $\chi_\delta(\psi_m)\ge(1-\delta^2)2^{cm}$ for every
$m\ge1$ and $0\le\delta<1$.
\end{theorem}

By the second inequality, a nonzero vector $v$ of stabilizer rank $R$
has squared fidelity $F(\psi_m,v)=|\langle\psi_m,v\rangle|^2/\norm v_2^2$
at most $R\,2^{-cm}$. Thus states of subexponential stabilizer
rank become nearly orthogonal to the target as the number of copies grows.

\subsection{Proof idea}\label{sec:idea}
The difficulty in adapting an exact rank argument is that a spectral
functional is invariant under nonzero rescaling. Even a residual vector
of arbitrarily small norm can therefore have large spectral value.
We instead use the given state to approximate an identity matrix,
for which planar stability controls the effect of the error.

Fix a binary linear code $D\le\F^k$ of dimension $r$. For $d\in D$,
let $S_d$ exchange qubit $i$ of one $k$-qubit register with qubit $i$
of the other whenever $d_i=1$. These swaps commute and are diagonal
in a common real Bell basis.
Since $S_dS_{d'}=S_{d+d'}$, their eigenvalues on each joint eigenspace
form a character $\sigma:D\to\{\pm1\}$.

We select a small joint eigenspace as in the exact rank construction~\cite{PS}.
Form $U$ from the Bell basis matrix by setting the columns outside this
eigenspace to zero. The remaining Bell vectors are orthonormal, so
$UU^\transpose$ projects onto the eigenspace. Isolating $S_0=I$ in the character
formula for this projector gives
\[
 I=2^r UU^\transpose-\sum_{d\in D\setminus\{0\}}\sigma(d)S_d .
\]
Our task is to approximate the nonzero columns of $U$ while keeping
every $S_d$ exact.

We start with an approximation to $2k$ CCZ triples at error $1/2$.
In each trial we randomly split the triples into two halves and test
whether both halves give the same coordinatewise product on the same
inputs. For a fixed pattern of $2w$ product errors, there are
$\binom{k}{w}$ possible common shifts, but the probability of a match
is at most $1/\binom{k}{w}$. Thus either a match is unlikely or there
are few possible shifts. In the latter case a random linear hash
separates any given target Bell label from its competitors with
high probability.

The hash gives each trial a matrix with a short column index.
We project the desired Bell vectors onto the joint column space of all
trials to obtain an approximation $W$ to $U$. Each new trial reduces the expected squared
distance to this space by a constant factor up to a small additive error.

Replacing $UU^\transpose$ by $WW^\dagger$ in the projector identity gives a
tensor close to the identity in Frobenius norm. We place the registers
in the plane so that the identity wires cross and the nonidentity swaps
have small total spectral contribution. The planar comparison theorem
then forces a large contribution from the projector term. The tripartite
stabilizer normal form turns this into a rank lower bound. Finally, averaging
Clifford symmetries of the target turns the bound at error $1/2$ into
a bound linear in squared fidelity at every input length.

\subsection{Related work}
Adelic comparison gives exponential lower bounds for $T$ and CCZ states
at exponentially small error~\cite{Ryan}. For powers of the $T$ state,
fidelity bounds of the form in Theorem~\ref{thm:fixed} hold with exponents
$561/162500\approx 0.003452$ in~\cite{LD} and
$1/384\approx 0.002604$ in~\cite{LZapprox}, compared with our $0.003403$.

Both works extend the controlled-swap construction of~\cite{LZ}.
They contract two approximate states on reflected triangles and
subtract selected terms to control the error. We first test agreement
between the halves of one CCZ approximation and reconstruct the Bell
vectors by projection. We then contract two copies of the reconstructed
matrix and subtract the exact swaps fixed by the projector identity.
All three fidelity bounds combine the Clifford averaging argument
of~\cite{KS} with tensor powers.

\section{The geometric cost of the identity and swaps}\label{sec:plane}
To use the projector identity in Section~\ref{sec:idea}, we need a
measure that assigns a larger value to the identity than to each
nonidentity partial swap. Ordinary matrix rank cannot do this, since all these
operators are permutation matrices of full rank.

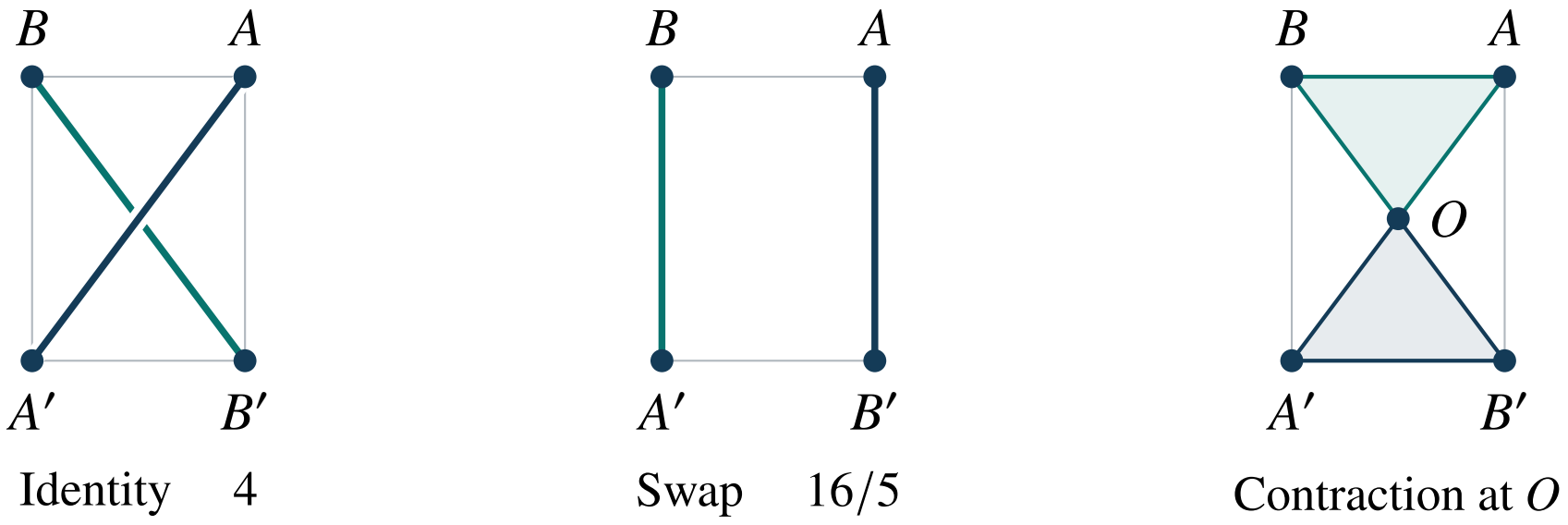
\begin{figure}[htbp]
\centering
\begin{tikzpicture}[x=1.27cm,y=1.27cm,site/.style={circle,fill=ink,inner sep=1.65pt},
 wire/.style={line width=1.4pt,line cap=round}]
\foreach \x/\j in {0/1,3.55/2,7.1/3}{
 \begin{scope}[xshift={\x*1.27cm}]
 \coordinate (A) at (0.6,0.8); \coordinate (B) at (-0.6,0.8);
 \coordinate (Ap) at (-0.6,-0.8); \coordinate (Bp) at (0.6,-0.8);
 \coordinate (O) at (0,0);
 \draw[slate!45,thin] (B) rectangle (Bp);
 \ifnum\j=1
   \draw[wire,sea] (B)--(Bp);
   \draw[wire,ink,preaction={draw=white,line width=4pt}] (A)--(Ap);
   \node[font=\small] at (0,-1.55) {Identity \quad $4$};
 \fi
 \ifnum\j=2
   \draw[wire,ink] (A)--(Bp); \draw[wire,sea] (B)--(Ap);
   \node[font=\small] at (0,-1.55) {Swap \quad $16/5$};
 \fi
 \ifnum\j=3
   \filldraw[fill=sea!10,draw=sea,thick] (B)--(A)--(O)--cycle;
   \filldraw[fill=ink!10,draw=ink,thick] (Ap)--(Bp)--(O)--cycle;
   \node[site,label=right:{$O$}] at (O) {};
   \node[font=\small] at (0,-1.55) {Contraction at $O$};
 \fi
 \node[site,label=above:$A$] at (A) {};
 \node[site,label=above:$B$] at (B) {};
 \node[site,label=below:$A'$] at (Ap) {};
 \node[site,label=below:$B'$] at (Bp) {};
 \end{scope}}
\end{tikzpicture}
\caption{One qubit pair at $x=3/5$. The inputs are at $A',B'$ and the
outputs at $A,B$. The identity wires (left) have total length $4$ and
cross without interacting. Swapping the outputs (middle) reduces the
total wire length to $16/5$. In the projector construction (right),
the two column registers meet and are contracted at the origin $O$.}
\label{fig:geometry}
\end{figure}

The key is to keep track of which input connects to which output.
For one pair of qubits, place the inputs at $A',B'$ and the outputs
at $A,B$ as in Figure~\ref{fig:geometry}. The identity connects opposite
corners along the diagonals. Swapping the outputs replaces both diagonals
by shorter sides. The planar spectral functionals of~\cite{EG,ATG}
assign each of these tensors a cost equal to the total length of its wires.

Planar stability forces an accurate approximation to the identity to
retain nearly its full cost. In Section~\ref{sec:sector} we choose the
swaps so that even their signed sum has substantially lower cost.
The projector term must then have high cost. We turn this requirement
into a lower bound on the number of stabilizers needed to reconstruct it.

\paragraph{Placing the registers.}
For $0<x<1$ put $y_x=\sqrt{1-x^2}$ and place
$A=(x,y_x)$, $B=(-x,y_x)$, $A'=-A$, $B'=-B$, and $O=(0,0)$.
Write $\Lambda_x=\{A,B,A',B'\}$. For a finite set $\Lambda$ of at least two points
let $W(\Lambda)$ be half the perimeter of its convex hull, with the length
convention for a segment. The triangles $ABO$ and $A'B'O$ have width
$1+x$, and $W_x=W(\Lambda_x)=2(x+y_x)$.

\paragraph{Compatible systems.}
A tensor on $\Lambda$ has one finite-dimensional complex vector space per site.
Products group factors at equal sites. A system assigns each $\Lambda$ a nonnegative
functional $F_\Lambda$, normalized to one on nonzero simple tensors and zero on zero.
It is monotone under local linear maps, multiplicative on products, and additive
on direct sums with separate blocks at every site. Define the cost of $Z$ by
\[
 H(Z)=W(\Lambda)\log F_\Lambda(Z),\qquad H(0)=-\infty .
\]
We also require that adjoining a one-dimensional factor at an unused site
preserves $H$, and that a common label $\sum_{b=1}^d\bigotimes_{i\in \Lambda}\ket b_i$
has value $W(\Lambda)\log d$. Thus a wire of dimension $2^q$ between two sites has value
$q$ times their distance. Nonzero rescaling preserves $H$ by applying the
scalar and its inverse locally. For $N$ tensors $Z_1,\ldots,Z_N$ of the
same format, folding their direct sum onto that format gives
\begin{equation}\label{eq:sum}
 2^{H(\sum_{j=1}^N Z_j)/W(\Lambda)}\le \sum_{j=1}^N 2^{H(Z_j)/W(\Lambda)}.
\end{equation}
If each term has cost at most $h$, their sum has cost at most
$h+W(\Lambda)\log N$. At fixed sites, a sum of cost $h+\Omega(k)$ therefore
requires $N=2^{\Omega(k)}$ terms. We use the width of the sites where
the sum is taken.

We use compatible systems on the plane, so that a single $H$ can compare
several placements. Write $H_{x,\eta}$ for cost at the rectangle $\eta \Lambda_x$,
and $H_x=H_{x,1}$. These subscripts indicate the locations of the four factors.

Let $I$ be the identity on two $k$-qubit registers, with inputs at
$A',B'$ and outputs at $A,B$. It is the product of two shared labels.
Put $w=4k$, so $H_x(I)=w$ and $\fnorm I^2=2^{2k}$.
Write $h_2$ for binary entropy.

\begin{corollary}\label{cor:plane}
For $0<x<1$ and $k\ge1$, suppose $X$ is a complex tensor of the same
format as $I$ and $\alpha=\log(1+3\fnorm{I-X}/\fnorm I)<1$. Then
\[
 (1-\alpha)\bigl(w-\sup_H H_x(X)\bigr)\le W_x h_2(\alpha),
\]
where the supremum is over compatible systems on the plane.
\end{corollary}
\begin{proof}
Use the two-dimensional modular flat of~\cite{ATG}. Its flat diagonal law
and spectral properties give ordinary complex systems on the plane
satisfying all the conditions above. Every upper bound in this section
and the next uses only those conditions and hence holds for every system
in our class. Apply the final clause of the modular approximation theorem
of~\cite{ATG} with $Y=I$, $Z=X$, $L=I-X$, and $G=0$. It allows arbitrary
complex $Z,L$ and sets $\beta=0$. The geometric factor $\Delta(\Lambda_x)$ is
the half-perimeter $W_x$. The only term besides entropy is $\alpha K_L$.
Evaluating the geometric bound at $O$ gives
$0\le K_L\le 4k-w=0$, since all four corners are at unit distance
from $O$. Enlarging the supremum can only decrease the left-hand side.
\end{proof}

The projector and the swaps favor different rectangles. A narrow triangle lowers
the cost bound for a stabilizer term, while a wide rectangle increases
the saving from each swap. The next lemma connects both placements to
the same target by wires.

\begin{lemma}\label{lem:transport}
Put $L_x(b)=1-xb-y_xy_b$. Suppose $w=O(n)$ and for some fixed
$\gamma>0$ and all sufficiently large $n$ a tensor $Z$ satisfies
\[
 H_{b,\eta}(Z)\le\eta\big[w-wL_x(b)-\gamma n\big]
\]
for every system and every $0<\eta<1$. Then $H_x(Z)\le w-\Omega(n)$
uniformly over systems.
\end{lemma}
\begin{proof}
Join each site of $\eta \Lambda_b$ to the corresponding terminal of $\Lambda_x$
by a wire of the dimension of that factor. Contract each old leg with
its wire. The total additional cost is
\[
 w\sqrt{1-2\eta(1-L_x(b))+\eta^2}
 =w\big[1-\eta(1-L_x(b))+O(\eta^2)\big].
\]
Choose a sufficiently small fixed $\eta$ so the remainder is at most
$\eta\gamma n/2$.
\end{proof}

We apply this lemma with $n=k$ separately to a source contraction $M$ and a
correction $R$. If $\fnorm{M-R-I}/\fnorm I=o(1)$, they cannot both
have a uniform linear deficit at the target. Indeed, \eqref{eq:sum}
would give $\sup_H H_x(M-R)\le w-\Omega(k)$, whereas
Corollary~\ref{cor:plane} gives at least $w-o(1)$.

To bound the cost of $M$, we will place each stabilizer term on one
of the triangles in Figure~\ref{fig:geometry}, with its column index at
$O$. The next bound shows how shortening that index reduces the cost.

\begin{lemma}\label{lem:cap}
At the triangle $\eta ABO$ of parameter $b$, a stabilizer state with
$n_A,n_B,\ell$ qubits at the three sites has cost at most
$\eta[b(n_A+n_B)+(1-b)\ell]$. The same holds on the opposite triangle.
\end{lemma}
\begin{proof}
By the tripartite stabilizer normal form~\cite{BFG},
local Cliffords transform the state into a product of EPR pairs, GHZ
triples and local qubits. Charge $\eta b$ per outer qubit and
$\eta(1-b)$ per central qubit. The charges on an EPR pair sum to its
length, and those on a GHZ triple sum to the triangle width $\eta(1+b)$.
Local qubits cost zero.
\end{proof}

\section{The partial-swap projector}\label{sec:sector}
How can we use the shorter wires of Section~\ref{sec:plane} to reconstruct
the identity? On one pair of qubits the swap $S_1$ acts by $-1$ on the
singlet $(\ket{01}-\ket{10})/\sqrt2$ and by $+1$ on its orthogonal
complement. If $P_-$ projects onto the singlet, then $I=2P_-+S_1$.

For $k$ pairs, the expansion of $2^k P_-^{\otimes k}=(I-S_1)^{\otimes k}$
contains terms that swap just one pair. These save only a constant in
wire length, whereas Section~\ref{sec:plane} requires a saving linear
in $k$ for the whole sum of nonidentity swaps. We use a binary linear
code to restrict which swaps occur. This enlarges the projector, but
ensures that every nonidentity swap exchanges $\Omega(k)$ pairs.

\subsection{Codes and Bell labels}
Recall the code $D$ and swaps $S_d$ from Section~\ref{sec:idea}.
To identify the character of each Bell vector, use the real Bell basis
indexed by $a=(x,y)\in\F^{2k}$,
\[
 B_a=2^{-k/2}\sum_{b\in\F^k}(-1)^{b\cdot y}\ket{b,b+x}.
\]
Different $x$ give disjoint supports, and for fixed $x$ the signs form
the Fourier basis. On pair $i$ only $(x_i,y_i)=(1,1)$ gives the singlet.
Thus $p(a)=x*y$, with $*$ denoting coordinatewise multiplication,
marks the singlet positions. Each such position contributes a minus
sign when swapped, so $S_d B_a=(-1)^{d\cdot p(a)}B_a$.

Let the rows of $G$ form a basis of $D$. The syndrome $Gp(a)$ records
the $r$ sign bits for these generators. Thus the joint eigenspaces,
or sectors, have label sets
$\cS_s=\{a:Gp(a)=s\}$ for $s\in\F^r$.

\begin{lemma}\label{lem:sector}
There exist a character $\sigma:D\to\{\pm1\}$ and a nonempty label set
$\cS$ of size at most $2^{2k-r}$ such that the matrix $U$ with columns
$B_a$ for $a\in\cS$ and zero otherwise satisfies
\begin{equation}\label{eq:identity}
 \norm U_{\op}=1,\qquad
 I=2^r UU^\transpose-\sum_{d\in D\setminus\{0\}}\sigma(d)S_d.
\end{equation}
\end{lemma}
\begin{proof}
Every syndrome $s$ occurs, since we can take $x$ all ones and solve
$Gy=s$. Choose a smallest sector $\cS=\cS_s$. Its size is at most
the average $2^{2k-r}$. For $\sigma(G^\transpose v)=(-1)^{v\cdot s}$,
the signed average $2^{-r}\sum_{d\in D}\sigma(d)S_d$ fixes $B_a$ if
$Gp(a)=s$ and kills it otherwise, by character orthogonality.
It therefore equals $UU^\transpose$ since the nonzero columns of $U$
are orthonormal. Isolating $S_0$ gives~\eqref{eq:identity}.
\end{proof}

\paragraph{Choosing the code.}
Each extra generator halves the average sector size but doubles the
number of codewords. At $\Lambda_u$ each swapped pair saves $4(1-y_u)$ in
wire length, giving a factor $2^{-\lambda}$ in~\eqref{eq:sum}.
To retain a linear saving at the target $\Lambda_x$, choose $x,u\in(0,1)$
and a rate $\rho>0$ satisfying
\begin{equation}\label{eq:capacity}
 \lambda=\frac{4(1-y_u)}{W_u}<1,\qquad
 \rho<C_x(u):=1-\log(1+2^{-\lambda})-\frac{4L_x(u)}{W_u}.
\end{equation}
Set $r=\lfloor\rho k\rfloor$. Choose a subspace $D\le\F^k$ of dimension
$r$ such that
\begin{equation}\label{eq:cczcode}
 \sum_{d\in D\setminus\{0\}}2^{-\lambda\wt(d)}
 \le 2^r\left(\frac{1+2^{-\lambda}}{2}\right)^k.
\end{equation}
For a uniform linear map $A:\F^r\to\F^k$, each nonzero input has uniform
image. Thus $\mathbb E\sum_{v\in\F^r\setminus\{0\}}2^{-\lambda\wt(Av)}$
is at most the right side of~\eqref{eq:cczcode}, which is below one
by~\eqref{eq:capacity}. Choose $A$ with sum at most its mean. Each
nonzero kernel vector would contribute one, so $A$ is injective.
Take $D=\operatorname{im}A$.

Fix a smallest sector $\cS=\cS_s$ and put $M=2^{2k-r}$. Each swapped
pair imposes one equality on a fixed string, so $\operatorname{tr}S_d
=2^{2k-\wt(d)}$. Taking the trace of each character projector bounds
every sector size by $M(1+\sum_{d\in D\setminus\{0\}}2^{-\wt(d)})\le2M$
by~\eqref{eq:cczcode} and $\lambda<1$.

\subsection{The cost of a reconstructed projector}
By Lemma~\ref{lem:sector}, $2k-r$ bits suffice to index the nonzero columns
of $U$. In a stabilizer approximation to $U$, shortening the column index
lowers the cost per term by Lemma~\ref{lem:cap}. More terms are then needed
to account for the cost of the identity. The factor $2^r$ in~\eqref{eq:identity}
determines the required accuracy.

\begin{lemma}\label{lem:budget}
Fix parameters satisfying~\eqref{eq:capacity} and $0<b<1$.
Suppose that, as $k\to\infty$, a matrix $W$ is a sum of $N$ terms,
each obtained from a stabilizer on $(k,k,\ell)$ qubits by a linear map
on its last register, and
\[
 \norm W_{\op}\le 1,\qquad 2^{2r-2k}\fnorm{W-U}^2=o(1).
\]
Then
\[
 (1+b)\log N\ \ge\ (1-b)(2k-\ell)-2k L_x(b)-o(k).
\]
\end{lemma}
\begin{proof}
Since $W$ and $U$ are contractions, expanding $WW^\dagger-UU^\dagger$
as $(W-U)W^\dagger+U(W-U)^\dagger$ gives
$\fnorm{WW^\dagger-UU^\dagger}\le 2\fnorm{W-U}$.
Put $P=2^r WW^\dagger$ and $R_0=\sum_{d\in D\setminus\{0\}}\sigma(d)S_d$.
As $U$ is real, Lemma~\ref{lem:sector} gives
$\fnorm{P-R_0-I}/\fnorm I=o(1)$.

At $\eta \Lambda_u$ each swapped pair saves $4\eta(1-y_u)$, so
\eqref{eq:sum} and~\eqref{eq:cczcode} give
\[
 2^{(H_{u,\eta}(R_0)-4k\eta)/(\eta W_u)}
 \le\sum_{d\in D\setminus\{0\}}2^{-\lambda\wt(d)}
 \le 2^{-4k L_x(u)/W_u-(C_x(u)-\rho)k}.
\]
Lemma~\ref{lem:transport} gives $H_x(R_0)\le4k-\Omega(k)$.

On each triangle Lemma~\ref{lem:cap} bounds the cost per stabilizer by
$\eta[2k-(1-b)(2k-\ell)]$. Apply~\eqref{eq:sum} separately to $W$
and $\overline W$, since conjugation preserves stabilizers.
Decoding and contracting the column registers by
$\sum_{a\in\F^{2k}}\bra a\otimes\bra a$ are local at $O$, giving
\[
 H_{b,\eta}(P)\le\eta\big[4k-2(1-b)(2k-\ell)+2(1+b)\log N\big].
\]
If the bound failed by $\Omega(k)$ along a subsequence,
Lemma~\ref{lem:transport} would give $H_x(P)\le4k-\Omega(k)$ there,
contradicting Corollary~\ref{cor:plane} as in Section~\ref{sec:plane}.
\end{proof}

\section{Reconstruction from a noisy CCZ state}\label{sec:reconstruct}
Fix a rank-$R$ approximation $f$ with $\norm{f-c_{2k}}_2\le 1/2$.
Each trial compares its two halves and hashes the surviving Bell labels.
Lemma~\ref{lem:column} combines the resulting columns to produce the
matrix required by Lemma~\ref{lem:budget}.

\subsection{The product test}
To test $G(x*y)=s$ we need the nonlinear product $x*y$. Each half
supplies it as a CCZ phase. We convert the phases into bits and check
whether the two halves agree.

Write $C=\CCZ^{\otimes 2k}$. The vectors $Z^e c_{2k}$ for $e\in\F^{6k}$
form an orthonormal basis since $c_{2k}$ has constant modulus in the
computational basis. Expand the error as
\[
 f-c_{2k}=\sum_{e\in\F^{6k}}\alpha_e Z^e c_{2k},\qquad
 \sum_{e\in\F^{6k}}|\alpha_e|^2\le 1/4 .
\]
The CCZ twirl of~\cite{Liu} applies $C X^\xi C$ for uniform $\xi\in\F^{6k}$.
This is Clifford since a first difference of a cubic phase is quadratic.
We track each basis word separately, setting aside its twirl sign $(-1)^{\xi\cdot e}$.

Independently permute the $2k$ triples uniformly and split them
into two halves of $k$ triples. Write $(u_i,v_i,z_i)$ for the three
$k$-bit fault registers of half $i\in\{1,2\}$.
Since the Hadamard gate satisfies $\mathsf H Z=X\mathsf H$, applying
it to each bit of the third register turns the phase flip into a shift and gives
\[
 2^{-k}\sum_{a=(x,y)\in\F^{2k}}(-1)^{u_i\cdot x+v_i\cdot y}
 \ket{x,y,p(a)+z_i},
\]
since the ideal CCZ phase at $(x,y,t)$ is $(-1)^{t\cdot p(a)}$.
Postselect the two halves on equality of their three registers by
adding the first half into the second with CNOTs and projecting the
second onto zero. Once the inputs agree, the products agree exactly
when $z_1=z_2$. Write $z$ for the common shift on a match.

Compute the syndrome $G(p(a)+z)$ from the surviving product register,
postselect it on $s$, and project the product register against the
uniform plus state. For a uniform linear hash $h:\F^{2k}\to\F^\ell$
chosen independently, append $h(a)$ by CNOTs. Apply Hadamards to $y$,
add the result into $x$ and exchange the register order to obtain
$B_a$. Suppressing a common scalar $2^{-5k/2}$, a matching word gives
\begin{equation}\label{eq:shift}
 \sum_{a=(x,y)\in\cS_{s+Gz}}
 (-1)^{\sum_{i=1}^2(u_i\cdot x+v_i\cdot y)}B_a\otimes\ket{h(a)} .
\end{equation}
Unmatched words give zero. Clifford gates and computational postselection preserve stabilizer
rays or give zero, and projection against a plus state is a Hadamard
followed by computational postselection. In particular, the products came from the input
state and all subsequent tests were binary linear. The output on $f$
uses at most $R$ scaled stabilizers on registers of widths $(k,k,\ell)$.

\subsection{Which shifts to protect}
Even when the products agree, a common shift can select the wrong
sector in~\eqref{eq:shift}. We group shifts by Hamming weight and
protect the small classes against hash collisions. Each extra hash
bit halves the collision probability for each pair of labels and
lets us double the class size we protect. This also halves the bound
on the match probability for the remaining classes. Spending half
the $r$ bits saved by restricting to one sector, plus a logarithmic
overhead, therefore suffices to make the error vanish.

Put $t=r/2$ and let
\[
 L=\left\{z\in\F^k:\binom{k}{\wt(z)}\le2^t\right\}.
\]
Thus $0\in L$ and $|L|\le(k+1)2^t$. For each fixed fault word,
\begin{equation}\label{eq:match}
 \Pr(\text{match and }z\notin L)\le 2^{-t}.
\end{equation}
An odd total weight on
the third registers precludes a match. At weight $2w$ the permuted
support is a uniform $2w$-subset of $2k$ positions, so
\[
 \Pr(\text{match})=\frac{\binom{k}{w}}{\binom{2k}{2w}}
 \le\frac{1}{\binom{k}{w}}.
\]
Indeed the denominator counts in particular all subsets taking $w$
positions from each half. On a match $\wt(z)=w$, proving~\eqref{eq:match}.

We protect the target labels against collisions with the enlarged set
\[
 \mathcal A=\bigcup_{z\in L}\cS_{s+Gz},\qquad
 \ell=\left\lceil2k-r+t+2\log(k+1)+4\right\rceil .
\]
We have $|\mathcal A|\le 2M(k+1)2^t$. A target $a\in\cS$ is isolated
if no other label of $\mathcal A$ has the same hash. Each distinct
competitor collides with probability $2^{-\ell}$, so isolation fails
with probability at most $|\mathcal A|2^{-\ell}<1/2$.

\subsection{Projection onto the joint column space}
We project each desired Bell vector onto the span of all columns collected
so far. Each trial reduces the expected squared distance by a constant
factor up to a small error from collisions.

Let $V_j$ be the $4^k$ by $2^\ell$ matrix obtained from $f$ in trial
$j$, with the common scalar in~\eqref{eq:shift} divided out. Each trial
uses a fresh independent twirl, permutation and hash. Write $P_j$ for
the orthogonal projector onto the span of the columns of $V_1,\ldots,V_j$,
and put $P_0=0$.

\begin{lemma}\label{lem:column}
For $J=4k$, some realization gives $W=P_JU$ satisfying the hypotheses
of Lemma~\ref{lem:budget} with $N=JR$.
\end{lemma}
\begin{proof}
Every column of $W=P_JU$ lies in the span of the columns of
$V_1,\ldots,V_J$. Thus $W=\sum_{j=1}^J V_jK_j$ for some matrices $K_j$.
Right multiplication by $K_j$ acts only on the column register.
Since each $V_j$ uses at most $R$ scaled stabilizers before this map,
$N=JR$ terms suffice for every realization. Also
$\norm W_{\op}\le1$ since $P_J$ is an orthogonal projector.

It remains to bound the error.
Fix $a\in\cS$. In trial $j$, let $I_a$ be the indicator of isolation
and write $V_j\ket{h_j(a)}=d B_a+e_a$ with $e_a\perp B_a$. We claim
\begin{equation}\label{eq:moments}
 \mathbb E_\xi|1-d|^2\le 1/4,\qquad
 \mathbb E[I_a\norm{e_a}_2^2]\le \tfrac12 M2^{-\ell-t}.
\end{equation}
For the first bound fix the permutation and hash. The ideal input
contributes one to $d$. By~\eqref{eq:shift} each fault word in
$f-c_{2k}$ contributes to $d-1$ with multiplier zero or a sign.
Averaging over the twirl cancels cross terms between distinct words,
leaving at most $\sum_{e\in\F^{6k}}|\alpha_e|^2$.

For the second bound, isolation excludes all other Bell labels from
the ideal column and from matching words with shift in $L$. For the
remaining words, average over the twirl. By Bell orthogonality each
squared amplitude is multiplied by the number of other labels in its
shifted sector colliding with $a$.

We can now drop $I_a$ and use the unconditional collision probability
$2^{-\ell}$ for each of at most $2M$ competitors. Averaging over the
permutation using~\eqref{eq:match} gives at most
$2M2^{-\ell-t}\sum_{e\in\F^{6k}}|\alpha_e|^2$, proving~\eqref{eq:moments}.

Let $D_j=\norm{(I-P_j)B_a}_2^2$. Always $D_j\le D_{j-1}$. On isolation,
we can subtract the new column from $B_a$ and approximate the residual
in the previous span. Thus
\[
 D_j\le\norm{(I-P_{j-1})((1-d)B_a-e_a)}_2^2
 \le 2|1-d|^2D_{j-1}+2\norm{e_a}_2^2 .
\]
Condition on all earlier trials. Isolation is independent of the fresh
twirl, and the first estimate in~\eqref{eq:moments} holds for every
permutation and hash. With $p=\Pr(I_a=1)\ge1/2$ we obtain
\[
 \mathbb E[D_j\mid V_1,\ldots,V_{j-1}]
 \le(1-p+p/2)D_{j-1}+M2^{-\ell-t}
 \le\tfrac34D_{j-1}+M2^{-\ell-t}.
\]
Since $D_0=1$, iteration gives $\mathbb E D_J\le(3/4)^J+4M2^{-\ell-t}$.
Summing over at most $M=2^{2k-r}$ target labels and using $r\le k$
and $2t=r$ gives
\[
 2^{2r-2k}\mathbb E\fnorm{P_JU-U}^2
 \le 2^r(3/4)^{4k}+4\cdot2^{2k-\ell-t}
 \le (81/128)^k+\frac{1}{4(k+1)^2}.
\]
Choosing a realization with error at most the mean proves the claim.
\end{proof}

\section{Proof of the rank bound}\label{sec:transfer}
We first combine the geometric estimate with the reconstruction to
bound the rank of a CCZ approximation at error $1/2$. A circuit using
four $T$ states per CCZ transfers the bound to $T$ states. Finally,
Clifford averaging on tensor powers gives the fidelity bound for
both targets at every input length.

\subsection{The CCZ bound at error \texorpdfstring{$1/2$}{1/2}}
The hash saves $2k-\ell=r/2-O(\log(k+1))$ bits, while using $J=4k$
trials adds only $\log J$ to the logarithm of the number of terms.
Taking $R=\chi_{1/2}(c_{2k})$ in Lemmas~\ref{lem:budget}
and~\ref{lem:column} therefore gives
\begin{equation}\label{eq:rate}
 \liminf_{k\to\infty}\frac{\log\chi_{1/2}(c_{2k})}{k}
 \ge \frac{(1-b)\rho/2-2L_x(b)}{1+b}.
\end{equation}
For $(x,u,b,\rho)=(0.61767,0.85672,0.57331,0.21507)$ we have
$\lambda<1$, $C_x(u)>0.215077$ and the right side of~\eqref{eq:rate}
exceeds $0.027225$.
The numerical inequalities above can be checked by squaring rational
bounds for the square roots and using
$\ln z=2\sum_{j\ge0}v^{2j+1}/(2j+1)$ for $v=(z-1)/(z+1)$.
For $1\le z\le2$ the tail after $j=14$ is at most
$2v^{31}/(31(1-v^2))$. Bisection with these bounds encloses
$2^{-\lambda}$.

\subsection{Transfer to powers of the \texorpdfstring{$T$}{T} state}
To show $\chi_\delta(c_M)\le\chi_\delta(t_{4M})$, we need one measurement
branch of the conversion circuit that preserves the error bound after rescaling.

We use a four-$T$ temporary AND~\cite{Jones}. Its phase polynomial is
\[
 b-(b\oplus x)-(b\oplus y)+(b\oplus x\oplus y)=(-2+4b)xy.
\]
For an ancilla $b$ initially in $\ket+$, implement these four phases
using CNOTs, $T$, and $T^\dagger=S^\dagger T$ (here $S$ denotes the
phase gate). Hadamard followed by the phase gate produces $\ket{xy}$
with no residual phase. A controlled $Z$ to the third bit implements CCZ.
Measure the ancilla in the $X$ basis and correct the minus outcome by
controlled $Z$ on $x,y$. Injecting each $T$ by CNOT, computational
measurement and a phase correction uses one $t_1$.
The branches $b\in\mathcal B$ of this trace-preserving circuit give
ideal outputs $\gamma_b c_M$ with
$\sum_{b\in\mathcal B}|\gamma_b|^2=1$.
The sum of squared branch errors is at most $\delta^2$, so some branch
with $\gamma_b\ne0$ has error at most $|\gamma_b|\delta$. Dividing
by $\gamma_b$ preserves the rank bound.

\subsection{From one error to a fidelity bound}
Given a vector with nonzero overlap with the target, we can average
Clifford images of the vector to suppress its orthogonal component.
Applying this procedure to tensor powers lets us compare the cost of
reaching error $1/2$ with the exponential lower bound just proved.

\begin{proof}[Proof of Theorem~\ref{thm:fixed}]
We apply the Clifford averaging argument of~\cite{KS} to tensor powers.
For either target $\psi_n$ there is a random Clifford $A$ with
$\mathbb E A=\ket{\psi_n}\bra{\psi_n}$. For a single $T$ state
choose the identity or $D=(X+Y)/\sqrt2$ with equal probability,
where $X,Y$ are Pauli matrices. Conjugation by $D$ exchanges $X,Y$
and negates $Z$, so $D$ is Clifford. It fixes $\ket T$ and has trace
zero, hence $(I+D)/2=\ket T\bra T$. For a CCZ triple, the mean of
$\CCZ X^\xi\CCZ$ over uniform $\xi\in\F^3$ is the projector onto
$c_1$, since the mean of $X^\xi$ is the all-plus projector. Choose
independently on all factors.

Normalize $v$ and write $R=\chi(v)$ and $F=|\langle\psi_m,v\rangle|^2$.
We may assume $F>0$. Put $w=v^{\otimes j}$ and
$\alpha=\langle\psi_{mj},w\rangle$, so $|\alpha|^2=F^j$.
For independent choices $A_1,\ldots,A_L$ on this register,
\[
 \mathbb E\left\|\frac{1}{L\alpha}\sum_{i=1}^{L} A_i w
                   -\psi_{mj}\right\|_2^2
       =\frac{1-F^j}{L F^j}.
\]
Indeed, the vectors $A_iw-\alpha\psi_{mj}$ have mean zero and expected
squared norm $1-F^j$, and independence cancels the cross terms.
For $L=\lceil4F^{-j}\rceil$ some realization has error at most $1/2$
and rank at most $LR^j$, since each Clifford preserves stabilizer rank.

Let $j$ tend to infinity through multiples of eight. Put $k=mj/8$
for $T$ states and $k=mj/2$ for CCZ states. In both cases
$\chi_{1/2}(c_{2k})\le\chi_{1/2}(\psi_{mj})\le LR^j$ by the
four-$T$ conversion or equality. Divide logarithms by $j$ and apply
the rate bound~\eqref{eq:rate} from Lemmas~\ref{lem:budget}
and~\ref{lem:column} to obtain
\[
 \log R+\log(1/F)\ge
 \begin{cases}
 0.027225m/8 & \text{for $T$ states},\\
 0.027225m/2 & \text{for CCZ states}.
 \end{cases}
\]
Both right sides strictly exceed $cm$, proving the fidelity bound.
Projection onto the line through any vector within distance
$\delta<1$ of the target gives squared fidelity at least $1-\delta^2$.
This proves the finite-length estimate. For fixed $\delta$, the strict
margin above $cm$ eventually absorbs the constant $\log(1/(1-\delta^2))$.
\end{proof}

\begingroup\small
\subsection*{Acknowledgments}
We thank Jonas Helsen for the partial-swap projector construction for
exact stabilizer rank described in Section~\ref{sec:sector}.
This work was supported by the U.S. Department of Energy, Office of
Science, Office of Advanced Scientific Computing Research, Accelerated
Research in Quantum Computing under Award Number DE-SC0025336, as part
of the Genesis Mission AutoQEC project. This material is also based upon
work supported by the U.S. Department of Energy, Office of Science,
National Quantum Information Science Research Centers, Quantum Science Center.
This research used resources of the National Energy Research Scientific
Computing Center, a DOE Office of Science User Facility supported by the
Office of Science of the U.S. Department of Energy under Contract No.
DE-AC02-05CH11231 using NERSC award ALCC-ERCAP0040673.

\subsection*{AI Methodology}
The authors proposed applying the December 2026 tensor geometry results.
Starting from the partial-swap construction, Codex (GPT-6) developed
the reduction to crossing identity wires, the paired-product test, and
the projection argument. It adapted Clifford averaging to both
targets~\cite{KS}, checked the numerical constants with rational bounds,
and drafted the manuscript. The bounds in Theorem~\ref{thm:fixed}
are formalized in Lean~4, with the geometric estimates as hypotheses,
in the \href{https://github.com/unitaryfoundation/stabrank-research/blob/f7a130ed76ef751e3ec1bafed81bf9529f57a997/lean-projector/README.md}{\texttt{stabrank-research}} repository.
The formalization defines stabilizer states by affine support and a
quadratic phase. It does not formalize the equivalence of this definition
with the Clifford-orbit definition used here.

\endgroup
\end{document}